\documentclass[10pt,journal,compsoc]{IEEEtran}

\usepackage{graphicx}
\usepackage{amsmath,amssymb}
\usepackage{booktabs}
\usepackage{url}
\usepackage[hidelinks]{hyperref}

\newcommand{\cohStrat}{0.965}
\newcommand{\ctlPool}{0.526}
\newcommand{\ctlAdj}{0.530}
\newcommand{\ctlNorm}{0.523}
\newcommand{\ctlPath}{0.792}
\newcommand{\cohAbove}{0.465}
\newcommand{\cohStratFull}{0.906}
\newcommand{\ctlPoolFull}{0.534}
\newcommand{\ctlAdjFull}{0.517}
\newcommand{\ctlNormFull}{0.426}
\newcommand{\ctlPathFull}{0.843}
\newcommand{\sharePool}{5.7\%}
\newcommand{\shareAdj}{6.5\%}
\newcommand{\shareNorm}{5.1\%}
\newcommand{\sharePath}{62.8\%}

\newcommand{\sharePathFull}{84.4\%}
\newcommand{\ctlGrow}{0.480}
\newcommand{\ctlGrowFull}{0.466}
\newcommand{\shareGrow}{-4.4\%}

\newcommand{\spreadRun}{0.688}
\newcommand{\spreadPos}{0.642}

\newcommand{\ionKeep}{7,058}

\newcommand{\ionColl}{0.907}
\newcommand{\ionRand}{0.965}

\newcommand{\shareIon}{12.7\%}

\newcommand{\normPairs}{789}

\newcommand{\normRatio}{1.13}

\newcommand{\bandSmallN}{61}
\newcommand{\bandSmallMed}{0.416}
\newcommand{\bandLowN}{206}
\newcommand{\bandLowMed}{0.961}
\newcommand{\bandMidN}{495}
\newcommand{\bandMidMed}{0.975}
\newcommand{\bandHighN}{177}
\newcommand{\bandHighMed}{0.948}
\newcommand{\bandLargeN}{6}
\newcommand{\bandLargeMed}{0.553}
\newcommand{\bandMidTotal}{878}
\newcommand{\collStrat}{0.843}

\newcommand{\ddLocal}{0.102}
\newcommand{\ddRaw}{0.074}
\newcommand{\ddRandom}{0.064}

\newcommand{\rankOneDiff}{-0.160}
\newcommand{\rankTwoThreeDiff}{0.444}
\newcommand{\rankFullDiff}{0.385}
\newcommand{\cosIn}{0.032}
\newcommand{\cosRand}{0.029}
\newcommand{\looIn}{0.576}
\newcommand{\looOut}{0.394}
\newcommand{\aucUniv}{0.866}
\newcommand{\aucPool}{0.840}
\newcommand{\aucUnivFull}{0.808}
\newcommand{\aucPoolFull}{0.789}
\newcommand{\aucSubset}{0.519}
\newcommand{\aucGreedy}{0.0005}
\newcommand{\aucSizeI}{0.453}
\newcommand{\aucSizeII}{0.777}
\newcommand{\aucSizeIII}{0.919}
\newcommand{\aucSizeIV}{0.837}
\newcommand{\aucSizeV}{0.461}
\newcommand{\aucMid}{0.868}
\newcommand{\aucSubsetLo}{0.483}
\newcommand{\aucSubsetHi}{0.528}
\newcommand{\nTargets}{166}
\newcommand{\nSig}{14}
\newcommand{\minQ}{0.302}
\newcommand{\subsetN}{22,881}
\newcommand{\subsetUp}{39\%}
\newcommand{\subsetMed}{-0.003}

\newcommand{\subsetUpCtl}{39\%}
\newcommand{\subsetMedCtl}{-0.0030}
\newcommand{\subsetWilcox}{0.26}

\newcommand{\gene}[1]{\texttt{#1}}

\begin{document}
\bstctlcite{BSTcontrol}

\title{What Single-Deletion Metabolomics Can and Cannot Validate
       in a Growth-Coupling Gene-Deletion Database}

\author{Y-h.~Taguchi and Takeyuki~Tamura
\IEEEcompsocitemizethanks{
\IEEEcompsocthanksitem Y-h. Taguchi is with the Bioinformatics Center,
  Institute for Chemical Research, Kyoto University, Uji, Kyoto 611-0011,
  Japan.\protect\\
  Permanent address: Department of Physics, Chuo University,
  Tokyo 112-8551, Japan.\protect\\
  E-mail: tag@granular.com
\IEEEcompsocthanksitem T. Tamura is with the Bioinformatics Center,
  Institute for Chemical Research, Kyoto University, Uji, Kyoto 611-0011, Japan.
}}

\markboth{IEEE Transactions on Computational Biology and Bioinformatics}%
         {Taguchi and Tamura: Validating a Growth-Coupling Gene-Deletion Database}

\IEEEtitleabstractindextext{%
\begin{abstract}
Growth coupling makes production of a target metabolite a necessary
consequence of maximal growth, and databases such as MetNetComp enumerate tens
of thousands of gene-deletion strategies. Validation has not followed:
confirming a strategy needs the multiple-gene-deletion strain, which no
measurement covers at that scale. Single-gene-deletion data gives the additive
part of the response, and deletions that moved the metabolome in canceling
directions would weaken the combined effect. Two demands follow. The strong
demand, that the additive part reproduce the predicted accumulation of the
target, is not met: no target among \nTargets{} survives correction for
multiple testing. The weak demand, that the deletions move the metabolome in
non-canceling directions, is met. Raw intensities of 3,784 strains were
arranged as a third-order tensor retaining replicates and decomposed by
higher-order singular value decomposition. The 945 deletion gene sets reach a
median coherence percentile of \cohStrat{} against size-matched random sets.
Pool membership, network adjacency, effect magnitude and isozyme redundancy
account for little of the elevation, while gene sets sharing an annotated
subsystem reproduce \sharePath{}. Coherence ranks the deletion gene sets above
random sets of the same size, with an area under the curve of \aucMid{}, but
not above sets differing by one gene.
\end{abstract}

}

\maketitle
\IEEEdisplaynontitleabstractindextext
\IEEEpeerreviewmaketitle

\section{Introduction}

Growth-coupled production turns strain design into an optimization problem.
A metabolic network is modified so that, in every flux distribution achieving
maximal growth, the target metabolite is produced at a positive rate. Production
then becomes a necessary consequence of growth, and selection for growth
selects for production. Constraint-based methods compute the gene deletions
that impose growth coupling, and the computation is now routine enough that
the results have been collected into databases. MetNetComp~\cite{tamura2023}
enumerates minimal and maximal gene-deletion strategies for genome-scale
metabolic models; for \emph{Escherichia coli} iML1515 the database holds
26,792 minimal strategies covering 443 target metabolites. Recent work has
extended the computation with trimming~\cite{trimgdel}, growth-to-production
ratios~\cite{ratgene}, database-enhanced search~\cite{dbgdel}, and deep
learning~\cite{deepgdel,graphgdel}, so the number of predicted strategies
continues to grow.

Experimental validation has not kept pace. Confirming that a strategy works
requires constructing the multiple-gene-deletion strain and measuring
production,
which has been done for individual cases but not at the scale of a database.
The gap is structural rather than incidental: a database with tens of thousands
of entries cannot be validated one strain at a time. What does exist at scale
is single-gene-deletion data. The Keio collection covers almost every nonessential
\emph{E. coli} gene, and Fuhrer et al.~\cite{fuhrer2017} measured the
metabolome of 3,810 Keio strains by flow-injection mass spectrometry. The
question addressed here is what such single-gene-deletion data can establish
about a database of multiple-gene-deletion strategies.

The answer requires care, because a strategy makes a claim about a
multiple-gene-deletion strain, while single-gene-deletion data gives the
\emph{additive part} of the response---the sum of the individual gene-deletion
effects. The combined effect of deleting several genes is not the sum of the
individual gene-deletion effects, and the additive part and the combined
effect cannot be separated with single-gene-deletion measurements alone. Separation,
however, is not required. If the individual gene deletions in a strategy moved
the metabolome in mutually canceling directions, the combined effect of the
gene deletions would be weakened rather than reinforced. Freedom from self-contradiction in the
additive part is therefore a property that a working design should possess, and
the additive part is worth examining for that reason.

What matters is not the division between additive and non-additive effects but
how much is demanded of the additive part. What a validation asks of the
additive part separates into the following two demands, which are not equally
attainable. The strong demand is that the additive part reproduce the
predicted outcome:
that the target metabolite accumulate in the single-gene-deletion strains of a
strategy. The strong demand requires the additive part to deliver a
quantitative prediction about a strain that was never measured, and the
metabolome data do not meet the strong demand. The weak demand is that the
genes of one strategy move the metabolome in directions that do not cancel one
another. The weak demand can be checked with single-gene-deletion data, and the
metabolome data do meet the weak demand.

Checking the weak demand needs a representation in which consistency among the
genes of a strategy is measurable. The published $z$-scores of
Fuhrer et al.~\cite{fuhrer2017} collapse the four replicates of each strain and
standardize each ion separately. Collapsing removes the replicate mode, without
which the ion-mode singular vectors used below cannot be estimated from a
tensor, and standardizing gives equal weight to ions that differ widely in how
much of their variation reflects the strains (Supplementary Section S2).
Returning to the raw intensities recovers the replicates, and retaining the
replicates as a mode of a third-order tensor allows higher-order singular value
decomposition to supply ion-mode singular vectors. Truncating the ion mode to a
small number of components is the feature extraction step of
tensor-decomposition-based unsupervised feature
extraction~\cite{taguchi2024}. Truncation is a linear operation, so truncation
cannot produce information that the additive part does not already contain;
what truncation changes is which directions of the additive part are examined.

The contributions of the present work are as follows.
\begin{itemize}
\item A separation of validation questions by what is demanded of the additive
      part of the response, together with the empirical result for each demand
      (Sections~\ref{sec:stage1} and~\ref{sec:coherent}).
\item A tensor representation that retains replicates as a mode, and a measure
      of internal consistency---\emph{coherence}---for a set of strains, calibrated
      against random sets of the same size (Section~\ref{sec:coherence}).
\item A set of controls that separates what does and does not account for the
      measured coherence. Set size, the \emph{pool} of strains that strategies draw
      on, adjacency in the metabolic network, the magnitude of the individual
      gene-deletion effects and the redundancy that isozymes introduce do not
      account for it; pathway membership reproduces the largest part of it,
      which places the coherence of gene-deletion strategies alongside pathway
      organization rather than explaining it away (Section~\ref{sec:controls}).
\item Observations about the structure of the database itself: the alternative
      genes listed by MetNetComp are complex subunits rather than isozymes, and
      expansion over alternative genes multiplies the 26,792 strategies into
      295,438 \emph{variants}, versions of one strategy that differ in the
      subunit chosen, whose subunits are not equivalent in the measured
      metabolome (Sections~\ref{sec:redundancy} and~\ref{sec:swap}).
\item A bound on what the measured coherence can do. It ranks a gene set of
      the database above a random gene set of the same size in \aucMid{} of
      pairs, so it could serve as a coarse filter; but it does not separate
      those sets from sets assembled to maximize coherence, nor from their own
      proper subsets (Section~\ref{sec:search}).
\end{itemize}

All data used here are public, and the analysis is reproducible from
acquisition to figures with the code accompanying the paper.

\section{Materials and Methods}

\begin{figure*}[t]
\centering
\includegraphics[width=\textwidth]{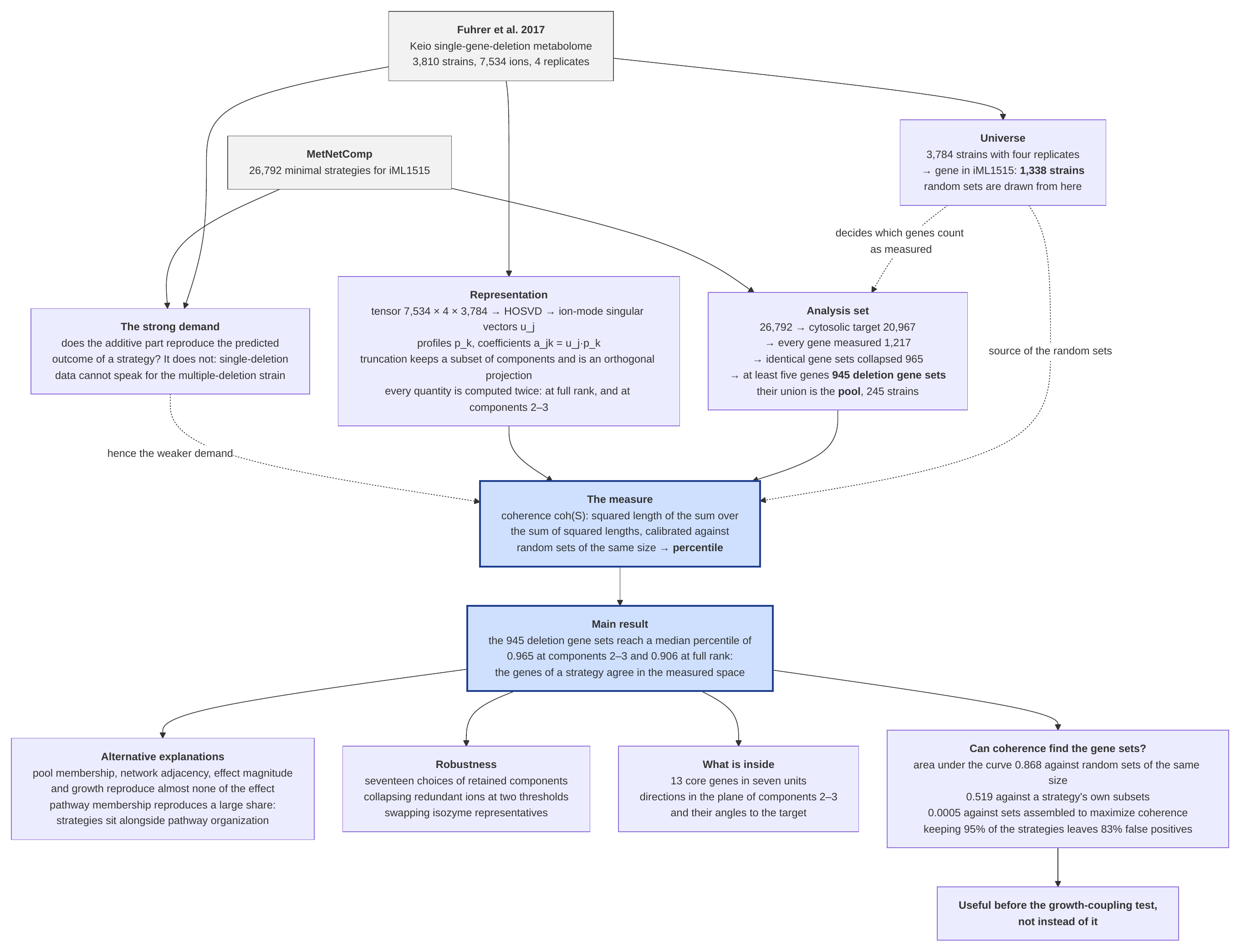}
\caption{Outline of the study. Two public data sets enter at the top: the
gene-deletion strategies of MetNetComp and the single-gene-deletion metabolome
of Fuhrer et al. One branch states the demand that single-gene-deletion data
cannot meet. The others build the gene sets to be tested, the set of strains
that random comparison sets are drawn from, and the representation of a
strain; together these define the coherence of a set and where it stands among
random sets of the same size. The four blocks at the bottom are the lines of
evidence that follow from the main result.}
\label{fig:flow}
\end{figure*}

Figure~\ref{fig:flow} outlines the whole analysis, and the subsections below
follow it in order.

\subsection{Gene-Deletion Strategies}
\label{sec:strategies}

MetNetComp~\cite{tamura2023} was used as the source of gene-deletion
strategies. A \emph{strategy} is one row of the database: a target metabolite,
a set of genes whose simultaneous deletion imposes growth coupling for the
target, the predicted maximal growth rate, and the predicted minimal production
rate. A strategy is \emph{minimal} in the sense that no proper subset of the
gene set imposes growth coupling, so every gene in the set is required in the
sense that restoring the gene breaks the coupling. Whether a single gene deletion
reduces growth on its own is a separate question; a gene that blocks a bypass
may be harmless alone.

The model used for \emph{E.~coli} is iML1515~\cite{monk2017}, a genome-scale
reconstruction of \emph{E.~coli} metabolism that lists the metabolites, the
reactions and their stoichiometry, and the gene--protein--reaction rules that
state which genes each reaction needs. Metabolites are named by BiGG
identifiers, in which a suffix gives the compartment. MetNetComp computes its
strategies on that model and introduces nothing of its own: every gene named
in a strategy is a gene of iML1515, carried over with its b~number, and every
target is one of its metabolites. A strategy is a subset of the genes of
iML1515, chosen so that deleting the subset imposes growth coupling. For
iML1515 the database holds 26,792 minimal
strategies over 443 target metabolites, of which 20,967 strategies have
cytosolic (\gene{\_c}) targets, 3,998 periplasmic (\gene{\_p}), and 1,827
extracellular (\gene{\_e}). The analysis is restricted to cytosolic targets,
because the measurement reflects mainly the cytosol: Fuhrer
et al.~\cite{fuhrer2017} extracted cell pellets after discarding the medium,
and the outer membrane passes small hydrophilic solutes through porin channels
that stay open in intact cells~\cite{nikaido2003}, so the periplasmic content
of a small metabolite is not held apart from the medium that is discarded.
Supplementary Section S1 gives the size at which a solute stops passing, and
records a trap in the acquisition of the strategies.

The same gene set frequently serves several targets---up to 63 in the whole
database, and up to 22 among the cytosolic strategies whose genes are all
measured---so the number of strategies and the number of distinct gene sets are
not interchangeable. The term \emph{deletion gene set} is used below when the gene
set alone is meant.

\subsection{Two Kinds of Redundancy Among Alternative Genes}
\label{sec:redundancy}

MetNetComp lists, for each strategy, \emph{alternative genes}: genes that
may replace a listed gene. The
semantics of the list follow from the gene--protein--reaction (GPR) rules of
iML1515, which state when a reaction \emph{proceeds}. A gene-deletion strategy
needs the condition under which a reaction \emph{stops}, so the rule is
negated:
\begin{itemize}
\item For an enzyme complex, \verb|A and B|, stopping the reaction requires
      $\lnot(A \land B) = \lnot A \lor \lnot B$. Deleting either subunit
      suffices, so the subunits are interchangeable within a strategy.
\item For isozymes, \verb|A or B|, stopping the reaction requires
      $\lnot(A \lor B) = \lnot A \land \lnot B$. Both must be deleted, so
      isozymes appear together in a strategy and are never interchangeable.
\end{itemize}
Only complex subunits can therefore appear as alternative genes. The
expectation was checked directly against the GPR strings of iML1515: each rule
was parsed as a Boolean expression (\texttt{and} binding before \texttt{or})
and evaluated with one gene deleted at a time, and a group was classified by
the verdict that holds in most of the reactions containing two or more of its
genes. The alternative genes listed beside one gene of one strategy form a group, and
the database holds 22 distinct groups over all its strategies. Of the 22, 19
consist of genes that each stop the reaction on their own. The remaining three have the form of one
complex in disjunction with another, for example
\begin{center}
\texttt{\small (fdoH and fdoG and fdoI) or}\\
\texttt{\small (fdnG and fdnI and fdnH)},
\end{center}
which is internally conjunctive. No group of isozymes appears among the alternative genes, and no
strategy in the database contains two members of one group.

The two kinds of redundancy act on different axes. Complexes multiply the
number of ways to write one strategy: choosing one subunit from each group
expands the 26,792 strategies into 295,438 variants, a factor of 11.03.
Isozymes multiply the number of genes within one strategy, because all members
must be deleted. The first affects which strategy is written down; the second
affects how many genes a strategy contains. Both are examined in
Section~\ref{sec:redundancy-results}.

\subsection{Metabolome Data}
\label{sec:data}

The metabolome data of Fuhrer et al.~\cite{fuhrer2017} comprise 15,540
flow-injection mass spectrometry samples over 3,810 strains of the Keio
collection~\cite{baba2006}, with 4,365 positive and 3,169 negative ions,
7,534 in total. An \emph{ion} is one $m/z$ feature and is not a compound: one
compound maps to several ions and one ion to several compounds.

The published $z$-scores collapse the replicates. The raw intensity files
retain them: 3,784 strains have four replicates, 22 have eight, three have
twelve, and the wild type has 192.

The four replicates of a strain are not exchangeable: they split 1--2 against
3--4, which is what the two clones and the double injection of the design of
Fuhrer et al.\ would produce. The contrast between the two pairs sums to zero
over the four replicates and so contributes nothing to the replicate mean,
whatever its origin. Ions differ widely in how much of their variation
reflects the strains, measured as a \emph{reliability} whose median is $0.233$
for positive and $0.388$ for negative ions. Both are set out in Supplementary
Section S2.

\subsection{Analysis Set}

Gene identifiers were mapped between MetNetComp (b~numbers) and the metabolome
data (gene names) using the annotation table of
PRECISE-1K~\cite{lamoureux2023}. The \texttt{synonyms} column is essential, because
matching on \texttt{gene\_name} alone leaves most strategies unusable.
iML1515 contains 1,516 genes, of which 1,515 have a reaction that names a
subsystem. Of the 1,516 genes, 1,333 are measured in the Keio collection
(0.879).

Only 373 of the 1,516 appear in any strategy with a cytosolic target, so
growth coupling calls on a small part of metabolism: most genes of iML1515
are never deleted by any strategy, because deleting them opens no coupling or
stops growth altogether. Of those 373, 344 are measured (0.922). Only 245 of
the 344 remain in the 945 deletion gene sets: a strategy is kept only when
every one of its genes is measured, so a gene disappears when every strategy
that deletes it also deletes some gene that was not measured.

The minimum of five genes in Table~\ref{tab:filter} applies to the annotated
pathways as well, so that the two are compared on the same footing.

Table~\ref{tab:universe} follows the measured strains to the set that every
random comparison is drawn from. Table~\ref{tab:filter} follows the
strategies from the whole database to the sets that are tested. The two
chains are built separately, from the measurement and from the database, and
meet only where Table~\ref{tab:filter} requires every gene of a strategy to
be measured, which is decided against the strains of
Table~\ref{tab:universe}.

Every quantity below is computed on strains, because each measurement belongs
to a strain. A Keio strain is the deletion of one gene, so a set of strains is
also a set of genes, and the two readings differ only where one gene has more
than one strain. Two sets of strains are named. The \emph{universe} $\mathcal{U}$
(Table~\ref{tab:universe}) holds the \textbf{1,338 strains} whose deleted gene
appears in a reaction of iML1515 that names a subsystem and is measured in the
Keio collection; it covers 1,333 distinct genes, five of them represented by
two strains each. The pool (Table~\ref{tab:filter}) is the union of the
945 deletion gene sets and holds \textbf{245 strains}. The pool is not
obtained by filtering the universe: it is whatever the strategies happen to
touch, which is $18\%$ of the universe, and asking whether that $18\%$ is
itself unusual is the purpose of the pool control.

\begin{table}[t]
\caption{From the measured strains to the universe. Each row applies one
condition to what the row above it leaves. The last two rows are equivalent in
effect, since all but one gene of iML1515 appears in a reaction that names a
subsystem and that one gene was not measured.}
\label{tab:universe}
\centering
\footnotesize
\setlength{\tabcolsep}{3pt}
\begin{tabular}{lr}
\toprule
Condition & Remaining \\
\midrule
Strains measured in exactly four replicates & 3,784 \\
Strain name resolves to a b~number          & 3,755 \\
The gene is in iML1515                      & 1,338 \\
The gene has a reaction with a subsystem    & \textbf{1,338} \\
\multicolumn{2}{l}{\quad These 1,338 strains are the universe.} \\
\bottomrule
\end{tabular}
\end{table}

\begin{table}[t]
\caption{From the database to the deletion gene sets, and from those sets to
the pool. Each row above the second rule applies one condition to what the
row above it leaves; the last row is not a further condition but the union of
the 945 sets, which is the pool.}
\label{tab:filter}
\centering
\footnotesize
\setlength{\tabcolsep}{3pt}
\begin{tabular}{lr}
\toprule
Condition & Remaining \\
\midrule
All minimal strategies for iML1515            & 26,792 \\
Target is cytosolic                           & 20,967 \\
Every gene of the strategy is measured        & 1,217 \\
Identical gene sets collapsed                 & 965 \\
At least five genes                           & \textbf{945} \\
\multicolumn{2}{l}{\quad These 945 sets are the deletion gene sets.} \\
\midrule
Distinct strains in the union of the 945 sets & \textbf{245} \\
\multicolumn{2}{l}{\quad These 245 strains are the pool.} \\
\bottomrule
\end{tabular}
\end{table}

The three counts are nested: each deletion gene set is a subset of the
245-strain pool, which is a subset of the 1,338-strain universe. A set of size
$n$ is tested against random subsets of $n$ strains drawn from the universe
unless the pool is named.

Deduplication differs by the side being tested. For tests about genes, one gene
set is counted once globally, because counting the same set once per target is
pseudo-replication. For tests about targets, one gene set is counted once per
target.

\subsection{Testing the Strong Demand}
\label{sec:strongtest}

The strong demand is that the additive part reproduce the predicted outcome:
that the target metabolite accumulate in the single-gene-deletion strains of a
strategy. Testing the strong demand needs the measured value of the target
itself, which narrows the strategies that can be used. The test reads that
value from the published $z$-scores of Fuhrer et al.~\cite{fuhrer2017}. The
tensor representation introduced below is not needed here, because the
quantity asked for is the level of one named compound rather than the
direction in which a strain moved.

The ions are tied to compounds by the annotation of Fuhrer
et al.~\cite{fuhrer2017}; how compounds that share the same annotated
ions are merged is described in Supplementary Section S9: one ion matches
several compounds whenever several fall inside the mass window, and merging
reduces the 2,472 compounds with an annotated ion to 1,402 distinct ion
patterns, so a compound name given for an ion is not a claim of independent
identification.
Three conditions were imposed on the strategies. The target must be cytosolic,
for the reason given in Section~\ref{sec:strategies}. The target must be
locatable in the data: the measured ions carry KEGG annotations and iML1515
annotates its metabolites with KEGG identifiers, so KEGG is the only namespace
the two sides share, and a target enters the test only if iML1515 gives it a
KEGG identifier that also appears among the annotated ions. A metabolite that
exists only inside iML1515, and one whose compound was not measured, both
fail the condition. Every gene of the strategy must be measured in the Keio
collection. Among the strategies that satisfy all three conditions, two that
pair the same KEGG compound with the same gene set are counted once, and the
strategies that remain cover 170 distinct targets.

Flow-injection mass spectrometry does not separate compounds of equal $m/z$,
and four groups among the 170 targets share an identical ion pattern, so the
170 targets give \textbf{\nTargets{} independent observations}.

The value of a compound in a strain is the median of the $z$-scores of its
annotated ions, taken relative to the median over all compounds in that
strain. For a strategy, the mean of that value over its $n$
single-gene-deletion strains is turned into a $t$ statistic against the mean
and standard deviation over all strains, with a finite-population correction
and no resampling; a target served by several strategies takes the median over
them, and its $p$ value is the rank of its own compound among all compounds.
Targets are not independent, because different targets are reached by
overlapping gene sets, so they were clustered by the rule used for the gene
sets, which leaves 32 clusters, and each cluster was calibrated by drawing a
random compound in place of each target compound 20,000 times. The statistic,
the correction and the calibration are given in full in Supplementary
Section S11.

\subsection{Tensor Representation and Decomposition}

The analysis is outlined in Fig.~\ref{fig:flow}.

\textbf{The tensor.} Let $y_{i,(r,k)}$ be the raw intensity of ion $i$ in
replicate $r$ of strain $k$, with $i = 1,\dots,I$, $r = 1,\dots,4$ and
$k = 1,\dots,K$. No logarithm is taken and negative intensities are kept.
Each sample is standardized across ions,
\begin{equation}
x_{irk} \;=\; \frac{y_{i,(r,k)} - m_{rk}}{s_{rk}},
\label{eq:norm}
\end{equation}
where $m_{rk}$ and $s_{rk}$ are the mean and the standard deviation of
$y_{\cdot,(r,k)}$ over the $I$ ions, so that every sample has mean $0$ and
variance $1$. Positive-mode and negative-mode ions are standardized
separately and then concatenated along the ion mode, giving
$I = 4{,}365 + 3{,}169 = 7{,}534$ and $K = 3{,}784$. The replicate mode has a
fixed length of four, so the tensor holds only the strains measured in exactly
four replicates: the 22 strains with eight replicates, the three with twelve
and the wild type with 192 are left out, which is why $K$ is 3,784 rather than
the 3,810 strains of the data set. The result is the
third-order tensor $\mathcal{X} = (x_{irk}) \in
\mathbb{R}^{I \times 4 \times K}$. The replicate
mode is kept; no averaging over $r$ is performed at this stage
(Supplementary Fig.~S1A).

\textbf{The decomposition.} Higher-order singular value
decomposition~\cite{delathauwer2000} writes
\begin{equation}
\mathcal{X} \;=\; \mathcal{G}
  \times_1 U^{(1)} \times_2 U^{(2)} \times_3 U^{(3)},
\label{eq:hosvd}
\end{equation}
with $\mathcal{G}$ the core tensor and each $U^{(m)}$ orthogonal. The factor
$U^{(m)}$ is obtained from the mode-$m$ unfolding of $\mathcal{X}$: for the
ion mode, $X_{(1)} \in \mathbb{R}^{I \times 4K}$ places $(r,k)$ in the
columns, and $U^{(1)}$ diagonalizes the Gram matrix of $X_{(1)}$,
\begin{equation}
X_{(1)} X_{(1)}^{\top} \;=\; U^{(1)} \Lambda^{(1)} U^{(1)\top},
\label{eq:mode1}
\end{equation}
with $\Lambda^{(1)} = \mathrm{diag}(\lambda_1 \ge \lambda_2 \ge \cdots)$
holding the eigenvalues in decreasing order (Supplementary Fig.~S1B).
The core tensor and the factors $U^{(2)}$ and $U^{(3)}$ are computed as well
but are not used below; only $U^{(1)}$ enters the analysis, and its first 50
columns are stored. Write
$\boldsymbol{u}_j$ for the $j$th column of $U^{(1)}$. The index $j$ runs over
the ion-mode singular vectors, $j = 1,\dots,I$, ordered by decreasing
$\lambda_j$; $\boldsymbol{u}_j$ is referred to as \emph{component $j$}. The
\emph{loading} of ion $i$ on component $j$ is the $i$th entry of
$\boldsymbol{u}_j$, written $U^{(1)}_{ij}$; the ions of largest absolute
loading are the ones whose variation across strains the component follows.
The second and third components taken together are written
\emph{components 2--3}; why
these two are kept is explained in Section~\ref{sec:truncation-method}.

\textbf{Profiles and coefficients.} The \emph{profile} of strain $k$ is the
replicate mean, centered per ion over all $K$ strains of the tensor:
\begin{equation}
p_{ik} \;=\; \frac{1}{4}\sum_{r=1}^{4} x_{irk}
  \;-\; \frac{1}{K} \sum_{k'=1}^{K}
        \frac{1}{4}\sum_{r=1}^{4} x_{irk'} .
\label{eq:profile}
\end{equation}
The center is taken over the $K$ strains, so the profiles sum to zero over the
tensor but not over any subset of it. Collecting the profiles as columns gives
the matrix $P$, one column per strain. The coefficients are
\begin{equation}
A \;=\; U^{(1)\top} P,
\qquad
a_{jk} \;=\; \boldsymbol{u}_j^{\top} \boldsymbol{p}_k .
\label{eq:coef}
\end{equation}
$U^{(1)}$ is orthonormal, so that
\begin{equation}
\sum_{j=1}^{I} a_{jk}^{2}
  \;=\; \boldsymbol{p}_k^{\top}
     \Big(\sum_{j=1}^{I}\boldsymbol{u}_j\boldsymbol{u}_j^{\top}\Big)
     \boldsymbol{p}_k
  \;=\; \|\boldsymbol{p}_k\|^{2},
\label{eq:parseval}
\end{equation}
and the coefficient vector of a strain has the same length as the profile
itself, so that the coefficients, unlike a strain-mode singular vector, carry
how far a gene deletion moved the metabolome; Supplementary Section S12 shows
why $U^{(1)}$ is not the matrix of left singular vectors of $P$.
Keeping only the components in a subset
$J \subseteq \{1,\dots,I\}$ replaces the left-hand side of
\eqref{eq:parseval} by a sum over $J$, which is the squared length of the
orthogonal projection of $\boldsymbol{p}_k$ onto
$\mathrm{span}\{\boldsymbol{u}_j : j \in J\}$. Truncation of the ion mode
is exactly that projection.

Two choices of $J$ are used below, and every quantity is computed in both.
The case $J = \{1,\dots,I\}$ keeps everything and is the profile
$\boldsymbol{p}_k$ itself; it is written \emph{full rank}. The case
$J = \{2,3\}$ keeps components 2--3 and describes a strain by the pair
$(a_{2k}, a_{3k})$, one point per strain (Supplementary Fig.~S1C). Section~\ref{sec:truncation-method} says why these two
components are the ones kept. The \emph{effect magnitude} of strain $k$ is
$\ell_k = \bigl(\sum_{j \in J} a_{jk}^{2}\bigr)^{1/2}$, the length of its profile
in the representation being used, which says how large the measured response
to deleting that one gene is.

\subsection{Coherence and Its Calibration}
\label{sec:coherence}

For a set $S \subseteq \mathcal{U}$ of $n$ strains,
\begin{equation}
\mathrm{coh}(S) \;=\;
  \frac{\bigl\|\sum_{k \in S}\boldsymbol{p}_k\bigr\|^{2}}
       {n \sum_{k \in S}\|\boldsymbol{p}_k\|^{2}} .
\label{eq:coh}
\end{equation}
The numerator adds the profiles of the members and compares the length of
the sum with the lengths that went into it (Supplementary Fig.~S1D).
Every $S$ below lies in the universe. For a deletion gene set, $S$ holds the
strains whose deleted gene is one of the genes of that set, so the 945
deletion gene sets of Table~\ref{tab:filter} give 945 choices of $S$; the
annotated pathways, the controls of
Section~\ref{sec:controlmethods} and the random comparison sets give further
choices of $S$ in the same way.

The coherence lies between 0 and 1, reaching 1 when the profiles share a
direction and a length. A pair of genes enters it with a weight that is the
product of the two effect magnitudes, so a pair in which both deletions move
the metabolome far dominates the value; the expansion that shows this, and the
relation to the order parameter of coupled oscillators, are in Supplementary
Section S12. When the directions are independent the cross terms vanish in
expectation, so $\mathbb{E}[\mathrm{coh}] = 1/n$ and the raw value depends on
set size.

Set size is therefore removed by calibration rather than by correction. For a
set of size $n$, random sets of the same size are drawn from the universe and
the \emph{percentile} of the observed coherence, its position in the
resulting distribution, is reported. A percentile of $0.5$ is the null median, and sets
of different sizes become comparable.

Set size enters twice. The calibration above uses it exactly, set by set, so
that the percentile no longer depends on $n$. The bands used in reporting
(Sections~\ref{sec:coherent} and~\ref{sec:search}) use it coarsely, grouping
the sets into the five ranges 5--10, 11--20, 21--30, 31--50 and above 50
strains once every percentile has been computed; they enter no calculation. They are reported because a
single number over all 945 sets mixes sets whose percentile can resolve with
sets whose percentile cannot. Profiles that do not agree add as a random walk,
so a random set of $n$ strains has a coherence of about $1/n$, while a set in
which a fixed share of the genes points one way keeps a coherence that does
not fall with $n$. A small set therefore cannot stand high against its null
however well its genes agree. The ranges were fixed when the medians of
Section~\ref{sec:coherent} were reported and are used unchanged in
Section~\ref{sec:search}; they were not chosen after the areas were seen, but
a statement that rests on the bands rests also on where the cuts fall.

The null is drawn from the universe rather than from the pool, so that the
question asked is whether the genes of a strategy agree more than measured
metabolic genes taken at random; the narrower question is answered separately
by the pool control, and the pool is in any case too small to serve as a
reference class. The number of draws, between 1,000 and 4,000 depending on the
analysis, resolves a percentile more finely than any difference reported
below. Both are recorded in Supplementary Section S8.

Strategies are nested within one another and are not independent, so the test
is repeated with each of the 56 Jaccard clusters of nested gene sets as one
observation. Where an isozyme group is collapsed to a single representative,
the representative is drawn at random and the whole procedure is repeated, and
an interval quoted for a collapsed value is the range of those repetitions.
Both are specified in Supplementary Section S12.

\subsection{Truncation of the Ion Mode}
\label{sec:truncation-method}

Each strain is measured on 7,534 ions, so each profile $\boldsymbol{p}_k$ is a
point in a space of 7,534 dimensions. \emph{Truncation of the ion mode} means
keeping only the coefficients $a_{jk}$ for a chosen few $j$ and discarding the
rest, so that each strain is described by a few numbers instead of 7,534. The
representation used throughout is components 2--3.

Truncation is a linear operation: by \eqref{eq:parseval}, keeping the
components in $J$ is the orthogonal projection of each profile onto
$\mathrm{span}\{\boldsymbol{u}_j : j \in J\}$. A projection removes
information and adds none. Truncation therefore cannot produce a quantity that the
additive part of the response does not already contain, and in particular
cannot recover the non-additive part that single-gene-deletion data never
measured. What truncation changes is which directions of the additive part are
examined. Any effect of truncation is a statement about where
in the measured space the agreement among gene deletions lies, never a claim
that the decomposition has extracted something the measurement did not hold.
Why components 2 and 3 are the ones retained, a sweep over seventeen choices
of retained components, and the quantity $\Delta$ that measures what
truncation does to a set are given in Supplementary Section S3.

\subsection{Construction of the Controls}
\label{sec:controlmethods}

Each control replaces the deletion gene sets by sets built to share one
property with them. \textbf{Only the observed set changes.} The null is the
same throughout: a set of $n$ strains is always compared with random sets of
$n$ strains drawn from the universe, as in Section~\ref{sec:coherence}, so
the percentile of a set is on the same scale for every control as the
$\cohStrat$ of the deletion gene sets. Results are in Section~\ref{sec:controls}.

\textbf{Pool membership} draws the set from the pool instead of the universe.
\textbf{Adjacency in the metabolic network} grows a connected set in the graph
in which two strains are joined when a reaction of one deleted gene and a
reaction of the other share a metabolite that is not a hub.
\textbf{Magnitude of the individual effects} matches the set on the decile
distribution of the effect magnitude $\ell_k$.
\textbf{Growth} matches it on the decile distribution of the coefficient
$a_{1k}$ of component~1, which stands for how well the strain grew.
\textbf{Annotated pathways} are the 28 subsystems of iML1515 that hold five
measured genes or more, once transport, exchange, biomass, maintenance, murein
recycling and the unassigned group are dropped as collections rather than
pathways. A further comparison, the \textbf{choice of complex representative},
replaces every listed representative by another member of its group of
alternative genes (Section~\ref{sec:redundancy}) and repeats the comparison
200 times. All six are constructed in full in Supplementary Section S13.

\subsection{Tests and Intervals}
\label{sec:tests}

A test is two-sided unless a direction was fixed before the data were seen.
Sign tests, Wilcoxon rank-sum tests, Spearman correlations, bootstrap
intervals for medians and the correction for multiple testing are defined in
Supplementary Section S10, which also lists the four places where a one-sided
test is used.

\subsection{Whether Coherence Identifies Deletion Gene Sets}
\label{sec:searchmethod}

The tests above ask how coherent the deletion gene sets are. A procedure that
used coherence to \emph{find} gene sets would need the converse: that sets of
high coherence are deletion gene sets. The converse is examined in
Section~\ref{sec:search} with the quantities defined here.

\textbf{Screening.} A threshold on the percentile retains a known share of the
945 deletion gene sets and admits a known share of random sets; the two fix
the factor by which a list of candidates would shrink, and are related in
Supplementary Section S13.

\textbf{Sets assembled to maximize coherence.} Starting from each gene in turn, the
gene that raises the coherence of the current set by the most is added, up to
the largest size among the deletion gene sets. The sets so produced are nested,
so one pass gives a set at every size. Genes are drawn either from the universe
or from the pool, and the procedure is run in both representations.

\textbf{Sets that are not deletion gene sets.} Four kinds are used, named here
in order of how closely they resemble a strategy. \emph{Universe sets} are
random sets of the same size drawn from the universe, which share nothing with
a strategy but their size. \emph{Pool sets} are random sets of the same size
drawn from the pool, and so are made of the genes that strategies use.
\emph{Subsets} are proper subsets of the 945, which differ from a strategy by
one gene or a few: the database holds minimal strategies, so removing any gene
leaves a set that no longer couples growth to its target while still sharing
almost all of its genes with one that does. \emph{Assembled sets} are the sets built above to maximize
coherence. How the subsets were enumerated is given in Supplementary
Section S13.

\textbf{Ranking and the area under the curve.} The score of a set is its
percentile (Section~\ref{sec:coherence}): the position of its coherence among
random sets of the same size drawn from the universe. The same null serves
every kind of set, so the scores are comparable between sizes and between
kinds. Each of the 945 deletion gene sets is paired with five
negatives of each kind at its own size: five universe sets, five pool sets, up
to five of its single-gene subsets, and five assembled sets. The area under the receiver operating
characteristic curve is the Mann--Whitney statistic with ties counted as one
half, which is the probability that a deletion gene set drawn at random scores
above a negative of that kind drawn at random. Areas are also reported within
the size bands of Section~\ref{sec:coherent}, each negative being assigned to
the band of the deletion gene set it was built from.

\textbf{Control for the bounded scale.} A percentile cannot exceed 1, so a set
whose percentile is near 1 has more room to fall than to rise, and the fall
seen when a gene is removed may belong to the scale rather than to the loss of
growth coupling. This control is not a negative, and what is compared is not
the level but the change: each deletion gene set is matched to a random set of
the same size that starts from nearly the same percentile, a gene is removed
from both, and the two changes are compared (Supplementary Section S13).


\section{Results}

\subsection{Demanding Reproduction of the Predicted Outcome}
\label{sec:stage1}

The strong demand asks the additive part to reproduce what a strategy
predicts: in the single-gene-deletion strains of a strategy, does the target
metabolite rise above the other compounds?

The test is defined in Section~\ref{sec:strongtest}.

\begin{figure}[t]
\centering
\includegraphics[width=\columnwidth]{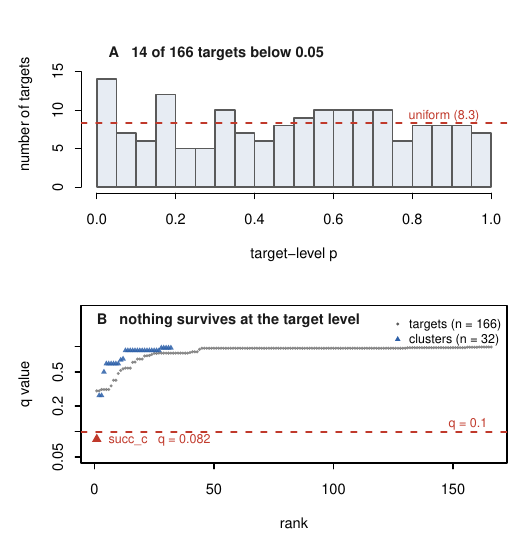}
\caption{Demanding reproduction of the predicted outcome. (A) Target-level
$p$ values depart little from uniformity: \nSig{} of \nTargets{} targets fall below $0.05$
against $8.3$ expected. (B) After Benjamini--Hochberg correction no target
reaches $q < 0.1$ (smallest $q = \minQ$); only the single-member cluster
\gene{succ\_c} reaches $q = 0.082$ at the cluster level.}
\label{fig:stage1}
\end{figure}

\textbf{Nothing survives at the target level.} Among the \nTargets{} independent
targets, \nSig{} reach $p < 0.05$, against 8.3 expected by chance
(Fig.~\ref{fig:stage1}A); the smallest
Benjamini--Hochberg~\cite{benjamini1995} $q$ is $\minQ$ and no target reaches
$q < 0.1$ (Fig.~\ref{fig:stage1}B). Clustering the targets by Jaccard
coefficient gives 32 clusters (Section~\ref{sec:strongtest}); after Monte
Carlo calibration of the smallest $p$ value within each cluster, one of the 32
reaches $q = 0.082$, and that cluster holds
\gene{succ\_c} alone.

The content of the one surviving case is informative. The single strategy that
entered the analysis deletes \gene{pyrD}, \gene{sdhA}, and \gene{dauA}.
\gene{sdhA} is succinate dehydrogenase, the enzyme that consumes the target,
and \gene{dauA} is a C4-dicarboxylate transporter, the transporter that moves
the target. What the additive part detects is a direct relation between one
enzyme or transporter and its substrate, not the effect of a
multiple-gene-deletion design. Accumulation is not growth coupling: deleting
\gene{sdhA} alone raises succinate, but deleting \gene{sdhA} alone does not
make production a necessary consequence of maximal growth, which is what the
strategy as a whole is designed to impose. The additive part sees the
accumulation and not the coupling, and the one target it reaches is the one
where the two happen to point the same way. The strong demand is therefore not
met, and the remainder of the paper
examines the weak demand: whether the genes of one strategy move the
metabolome in directions that do not cancel one another.

\subsection{Deletion Gene Sets Are Internally Coherent}
\label{sec:coherent}

\begin{figure}[t]
\centering
\includegraphics[width=\columnwidth]{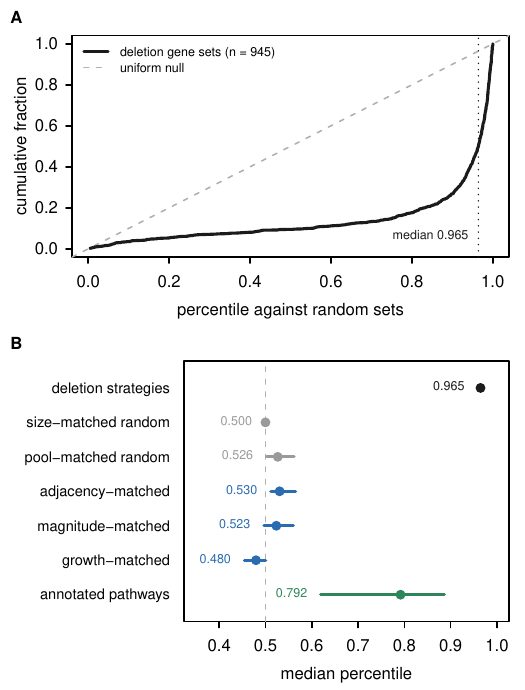}
\caption{Coherence of deletion gene sets and of the controls, all in the
components 2--3. (A) Cumulative distribution of the percentile of
each of the 945 deletion gene sets against size-matched random sets drawn from
the universe (1,338 strains). The dashed diagonal is the uniform distribution expected under
the null. (B) Median percentile of the coherence at each level, with a 95\%
bootstrap interval.
Size-matched random sets sit at $0.5$ by construction. The five controls
replace the deletion gene sets by random sets drawn from the pool (245
strains), by sets matched on adjacency in the metabolic network, on the effect
magnitude $\ell_k$ and on growth, and by gene sets that share an annotated
subsystem.}
\label{fig:coherence}
\end{figure}

Each of the 945 deletion gene sets is read as the set $S$ of its strains and
scored by the coherence of \eqref{eq:coh}. Measuring that coherence against
size-matched random sets from the universe (1,338 strains) gives a median
percentile of
\textbf{\cohStrat} in
components 2--3 and $\cohStratFull$ at full rank, with 90\% and 89\% of
sets above $0.5$ (sign test $p < 2\times 10^{-16}$). Treating each of the 56
Jaccard clusters of nested sets as one observation, by averaging the
percentiles of its members, the clusters still stand above random sets drawn
from the pool and averaged the same way (one-sided Wilcoxon rank-sum
$p = 9.1\times 10^{-6}$).
Fig.~\ref{fig:coherence}A shows the whole distribution: the cumulative
distribution lies far below the diagonal over the entire range, so the effect
is a shift of the bulk of the 945 sets and not a tail of extreme ones.

The shift is not uniform in set size. The bands group the sets after the fact
and play no part in the calibration (Section~\ref{sec:coherence}). Taken in
bands, the median percentile at
components 2--3 is $\bandSmallMed$ for the \bandSmallN{} sets of ten strains
or fewer, $\bandLowMed$ for the \bandLowN{} sets of 11 to 20 strains,
$\bandMidMed$ for the \bandMidN{} sets of 21 to 30, $\bandHighMed$ for the
\bandHighN{} sets of 31 to 50, and $\bandLargeMed$ for the \bandLargeN{} sets
above 50 strains. The result is carried by the \bandMidTotal{} sets of 11 to
50 strains. Sets of
ten strains or fewer sit at chance, and the likely reason is resolution rather
than absence: profiles that do not agree add as a random walk, so a random set
of $n$ strains has a coherence of about $1/n$, while one whose genes point
one way does not fall with $n$. The two separate only for large sets. The 6 sets above 50 strains are too few to read.

\subsection{What the Controls Leave}
\label{sec:controls}

The controls are constructed in Section~\ref{sec:controlmethods}. Five are
percentiles on one scale and appear in Table~\ref{tab:controls}. The choice of
complex representative is a different kind of comparison and is reported in
Section~\ref{sec:swap}, and acquisition order and position on the chromosome
are examined in the two-step form described below.

\begin{table}[t]
\caption{Five controls. The two rows above the rule are references: what the
deletion gene sets reach, and what the null reaches by construction. Each row
below the rule names a property that might explain why the deletion gene sets
are coherent, and the set of strains that carries that property and nothing
else. Pool membership, network adjacency, effect magnitude and growth are
built to the size of the deletion gene set they stand for, so pool membership
differs from the null only in where the strains are drawn from; the annotated pathways
keep whatever size the subsystem has and are calibrated against that size.
Every percentile is against the same null. Pathway membership reproduces the
largest share of the elevation above the null, and pool membership, network
adjacency, effect magnitude and growth each reproduce less than $9\%$ of it.}
\label{tab:controls}
\centering
\footnotesize
\setlength{\tabcolsep}{3pt}
\begin{tabular}{llrr}
\toprule
Candidate property & Observed set & 2--3 & Full \\
\midrule
\multicolumn{2}{l}{\textit{Deletion gene sets}} & \textbf{\cohStrat} & \textbf{\cohStratFull} \\
\multicolumn{2}{l}{\textit{The null: random sets of the same size}} & 0.500 & 0.500 \\
\midrule
Pool membership    & random, same size, pool     & \ctlPool & \ctlPoolFull \\
Network adjacency  & connected, same size        & \ctlAdj & \ctlAdjFull \\
Effect magnitude   & $\ell_k$ deciles, same size & \ctlNorm & \ctlNormFull \\
Growth             & $a_{1k}$ deciles, same size & \ctlGrow & \ctlGrowFull \\
Pathway membership & subsystem sets, own size    & \ctlPath & \ctlPathFull \\
\bottomrule
\end{tabular}
\end{table}

Each control replaces one candidate explanation while holding the rest of the
construction fixed. Table~\ref{tab:controls} gives the five at both ranks,
and Fig.~\ref{fig:coherence}B shows the five at components 2--3 beside the
deletion gene sets and the null.
Calibration has already removed set size, so random sets drawn from the
universe sit at $0.500$ whatever their size; the row for random sets of the
same size is the null and not a control. Pool membership, network adjacency,
effect magnitude and growth leave the effect where it was. Changing only the
source of the draw, from the universe to the 245 strains that the deletion
gene sets use, moves the value to $\ctlPool$, so the coherence is not a property
of the pool. Sets
matched on adjacency in the metabolic network reach $\ctlAdj$, so the coherence
is not a property of being connected. Sets matched to the deletion gene sets
in the decile distribution of the effect magnitude $\ell_k$
(Section~\ref{sec:controlmethods}) reach $\ctlNorm$, so the
coherence is not a property of the magnitude of the individual gene-deletion
effects. Sets matched to the deletion gene sets in the decile distribution of
the coefficient $a_{1k}$ of component~1, which stands for how well a strain
grew, reach $\ctlGrow$, so the coherence is not a property of poor growth.

The fifth control, pathway membership, is a comparison with another level of
organization rather than a candidate artifact. Gene sets that share a
subsystem reach $\ctlPath$, and Supplementary Section S3 develops what that
means; the percentile enters the comparison that follows.

The five become easier to compare on a common scale. The deletion gene sets sit
$\cohAbove$ above the null median of $0.500$, and a control that sits $x$ above
that median has reproduced a share $x / \cohAbove$ of the same distance. At
components 2--3 the pool reproduces $\sharePool$, adjacency $\shareAdj$, effect
magnitude $\shareNorm$, growth $\shareGrow$ and pathway membership
$\sharePath$; the full-rank shares are in Supplementary Section S14. Pathway
membership is the only control that reproduces a large share, and the share
falls from $\sharePathFull$ at full rank to $\sharePath$ at components 2 and 3.

Three further properties are examined in Supplementary Section S6 and none
accounts for the coherence. A batch effect exists in the data---strains
measured close together resemble one another---but the deletion gene sets do
not collect it: their strains are further apart in acquisition order and on
the chromosome than random strains of the same number (median percentile of
the within-set distance $\spreadRun$ and $\spreadPos$), so neither property
can have produced the result. Adjacency is present and fragmentary: the
largest connected component of a deletion gene set covers a median $0.345$ of
the set against $0.179$ for random sets from the pool, yet no strategy is
connected as a whole. The genes that appear in strategies do move the
metabolome further than the genes of the universe, by a factor of
$\normRatio$ in the median effect magnitude, but a set carrying that
enrichment and nothing else reaches only $\ctlNorm$, and each deletion gene
set exceeds its own matched counterpart in \normPairs{} of the 945 pairs.

One compound reaches the instrument as several ions, so a direction can be
counted more than once. Collapsing ions whose profiles correlate above $0.9$
leaves \ionKeep{} of the 7,534 and lowers the median percentile to \ionColl{},
against \ionRand{} when the same number of ions is discarded at random; the
part that belongs to the redundancy is \shareIon{} of the elevation above
$0.500$. Redundancy among the ions therefore raises the coherence without
accounting for it (Supplementary Section S7).

\subsection{Components 2 and 3 Carry the Structure of Strategies}
\label{sec:truncation-results}

Pathway membership reproduces a large share of the elevation, so what the
retained components hold is asked directly. For a set
$S$, let $\Delta(S)$ be the percentile of $S$ at components 2--3 minus the
percentile of the same set at full rank, both against random sets of the same
size; the two terms are computed on the same set, so whatever differs between
the two kinds of set cancels (Supplementary Section S3; the percentile at
each choice of retained components is drawn in Supplementary Fig.~S2A).

\textbf{Truncation raises strategies and leaves pathways where they were.} The
median of $\Delta$ is $+0.090$ for the deletion gene sets and $-0.011$ for the
28 annotated pathways, a difference of $+\ddLocal{}$ when each isozyme group
is collapsed to one representative (Wilcoxon $p$, median over the repetitions,
$1.8\times10^{-8}$). The same comparison without collapsing gives
$+\ddRaw{}$. Collapsing does two things at once: it removes the redundancy
among isozymes, and it leaves the set with fewer genes. Removing the same
number of genes at random does only the second, and gives $+\ddRandom{}$. All
three agree in sign, and collapsing makes the difference larger rather than
smaller (Supplementary Fig.~S2B). A sweep over the retained components agrees:
relative to the pool control, component~1 alone gives $\rankOneDiff{}$,
components 2--3 give $+\rankTwoThreeDiff{}$ and the full rank
$+\rankFullDiff{}$ (Supplementary Fig.~S2A). \textbf{No claim is made that
strategies exceed pathways in
coherence}: the comparison of levels depends on how isozyme redundancy is
handled, and 28 pathways are too few to settle it.

The chemistry of one retained component can be read. The negative pole of
component~3 is the de novo pyrimidine pathway in full---uracil, orotate,
dihydroorotate, aspartate and $N$-carbamoyl-aspartate---while component~2
admits no such reading. The conclusions do not depend on the identification,
since they hold at full rank as well.

\subsection{Isozyme Redundancy Does Not Inflate the Coherence}
\label{sec:redundancy-results}

Isozymes must all be deleted for a reaction to stop, so a strategy carries
every member of an isozyme group (Section~\ref{sec:redundancy}). If the
single-gene-deletion profiles of genes catalyzing one reaction resembled one
another, one reaction would be counted several times and the coherence would be
inflated.

\textbf{Resemblance is negligible.} The strains of the universe fall into 162
isozyme groups, giving 1,095 within-group pairs. The median cosine of those
pairs is $+\cosIn$ at components 2--3, against $+\cosRand$ for 20,000 random
pairs of the universe, a difference the data do not resolve (Wilcoxon
$p = 0.82$); at full rank it is $+0.026$ against $+0.008$, detectable with
1,095 pairs ($p = 0.0018$) but still leaving two genes of one group nearly
orthogonal. Genes that catalyze the same reaction have single-gene-deletion
profiles little more alike than two genes drawn at random.

Resemblance is also absent group by group: taking each of the 26 isozyme
groups that occur in strategies as one observation, the median of the
within-group cosines is $-0.104$, with 8 groups positive and 18 negative
(sign test $p = 0.076$), and the group cosines cover the whole available
range, from $-0.97$ for \gene{adhE} and \gene{mhpF} to $+0.99$ for \gene{gpt}
and \gene{hpt}.

Collapsing each group to a single representative does lower the median
percentile, to $\collStrat$. The lowering is not the removal of redundancy. Group by
group, the internal cosine of a group and the net effect of collapsing the group,
defined below, are uncorrelated (Spearman $\rho = -0.08$, $p = 0.7$; $+0.024$, $p = 0.91$
at full rank). \gene{gpt} and \gene{hpt} have an internal cosine of $+0.99$,
profiles almost identical, and collapsing that pair alone gives a median
percentile $0.220$ \emph{higher} than removing the same number of genes at
random from the same strategies; \gene{focA} and \gene{focB} point in opposite
directions ($-0.70$), and for them the same net effect is $-0.001$.

What collapsing removes is signal. Genes belonging to an isozyme group are
better aligned with the remainder of their own strategy than genes that do not
(leave-one-out cosine $+\looIn$ against $+\looOut$,
$p = 1.8\times 10^{-15}$), so collapsing discards the best-aligned members and
costs more than removing the same number of genes at random. Collapsing is
therefore not adopted as a correction, and values computed without
collapsing are used throughout.

\subsection{The Choice of Complex Representative Does Not Matter}
\label{sec:swap}

Complex subunits are interchangeable, and MetNetComp lists one representative
per complex. Of the 245 genes that the pool represents, 17 (6.9\%) are
representatives of a
complex; among the thirteen genes that occur in more than half of the deletion gene
sets (Supplementary Section S4), only \gene{aceE} is.
Replacing each listed representative by another member of its group of
alternative genes
(Section~\ref{sec:controlmethods}) moves the median percentile of the 337
affected strategies from $0.956$ to $0.924$; over all 945 deletion gene sets,
the fraction above $0.5$ goes from 90.4\% to 89.5\%. The conclusions do
not depend on which subunit the database happens to list.

The direction of the small change is not systematic: across the 16 listed
representatives that have a measured alternative, 10 fall and 6 rise (sign
test $p = 0.45$), and listed representatives have a \emph{smaller} median
effect magnitude than their alternatives ($3.74$ against $4.69$). Individual
substitutions are nonetheless large: for NADH dehydrogenase~I, twelve of the
thirteen subunits give percentiles between $0.88$ and $0.98$ while \gene{nuoA}
alone gives $0.694$, and \gene{sucA}$\to$\gene{sucB} shifts the percentile by
$-0.220$. \textbf{A choice that iML1515 treats as arbitrary is not arbitrary
in experiment.}

\subsection{What the Plane Holds: Core Units and Directions}
\label{sec:plane}

Two observations concern the database and the data rather than the strategies.

\textbf{Seven units carry most of the strategies.} Thirteen genes occur in
more than half of the 945 deletion gene sets, and collapsing isozymes by the
clause structure of the GPR rules leaves seven \emph{units}, a unit being the
genes that must all be deleted to stop one reaction: formate transport
(\gene{focA}, \gene{focB}, 91\%), pyruvate dehydrogenase (\gene{aceE}, 90\%),
L-serine deaminase (87\%), the \gene{eamA} transporter (78\%), purine
nucleoside phosphorylase (74\%), acetyl-CoA synthetase (65\%) and AMP
nucleosidase (60\%). The seven do not point in one direction in the plane of
components 2 and 3; \gene{focA} and \gene{focB}, isozymes of one reaction, lie
$134^\circ$ apart, so what is aligned is the strategy as a set and not the
genes individually (Supplementary Section S4, Table~S1, Fig.~S3).

\textbf{Targets are not a random draw from the measured metabolites.} The
deletion gene sets share a \emph{common direction}, the mean of their
directions in that plane, at $310^\circ$; taking all
target metabolites together against all non-target metabolites, the targets
lie closer to it: median angular distance $78.6^\circ$ against $97.1^\circ$,
and 62\% against 45\% within $90^\circ$ (odds ratio $1.99$, 95\% CI
$[1.20, 3.33]$, $p = 0.0055$). Adjusting for the number of annotated ions, the
number of candidate compounds and the magnitude of the loading preserves the
difference, which is no longer significant when each target is matched one to
one to a non-target (McNemar $p = 0.093$). Which strategy aims at which target
is not recoverable: after the additive row and column effects are removed, no
interaction survives permutation. One group runs the other way, the strategies
kept for a target in the chorismate branch, and the reversal does not follow
from set size (Supplementary Section S5; the three collections of directions
are drawn in Fig.~S3 and the 371 points of that figure are followed in
Table~S2).

\subsection{Coherence Ranks Deletion Gene Sets Above Random Sets, Not Above
Their Subsets}
\label{sec:search}

Coherence is high for deletion gene sets. Whether it is high \emph{only} for
them is a separate question, and the answer bears on whether the measurement
could guide a search for strategies (Section~\ref{sec:searchmethod}). It
separates them from random gene sets; it does not separate them from sets that
differ from a strategy by one gene.

\begin{figure}[t]
\centering
\includegraphics[width=\columnwidth,trim={0 0 259 0},clip]{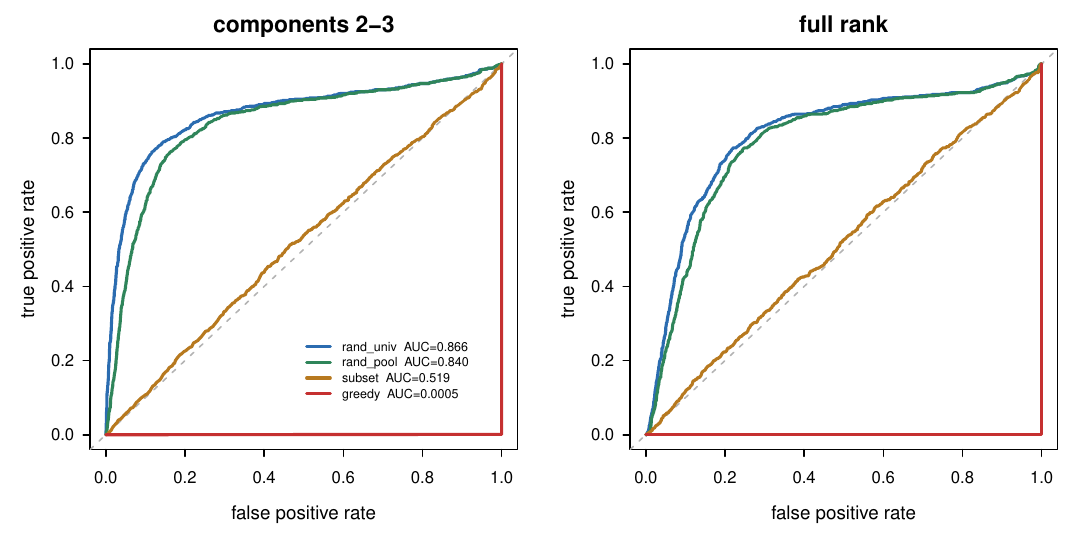}
\caption{Ranking the 945 deletion gene sets at components 2--3 against four
kinds of set that are not deletion gene sets, scored by the percentile of
their coherence (Section~\ref{sec:coherence}). Each deletion gene set contributes five negatives
of each kind at its own size: random sets drawn from the universe, random sets
drawn from the pool, its own single-gene subsets, and sets assembled to
maximize coherence. The dashed line is the diagonal. The curves at full rank
are in Supplementary Fig.~S4 (Supplementary Section S15).}
\label{fig:roc}
\end{figure}

\textbf{Against random sets the separation is clear.} Fig.~\ref{fig:roc} ranks
the deletion gene sets against random sets of the same size. The area under the
curve at components 2--3 is \aucUniv{} against sets drawn from the universe and
\aucPool{} against sets drawn from the pool, and at full rank \aucUnivFull{}
and \aucPoolFull{}. Sets drawn from the pool are the harder comparison, because
the pool holds the genes that strategies actually use.

\textbf{The separation is carried by the sets of middling size.} The bands of
Section~\ref{sec:coherence} are used unchanged; they are a coarse reading of
set size and the numbers below depend on where their cuts fall. The area
against random sets from the pool is \aucSizeI{} for the \bandSmallN{} sets of ten genes or fewer,
\aucSizeII{} for the \bandLowN{} sets of 11 to 20 genes, \aucSizeIII{} for the
\bandMidN{} sets of 21 to 30, \aucSizeIV{} for the \bandHighN{} sets of 31 to
50, and \aucSizeV{} for the \bandLargeN{} sets above 50. Over the
\bandMidTotal{} sets of 11 to 50 genes the area is \aucMid{}. The two end
bands sit at chance, which is where their percentiles already sat.

\textbf{As a filter the gain is bounded.} A threshold that retains 95\% of the
945 deletion gene sets also admits 83\% of random sets of the same size, so a
list of candidates shrinks by a factor of $1.2$. A threshold that retains half
of them admits $3.6\%$, a factor of $28$, but discards half the strategies. A
set of 25 genes drawn from the 245 of the pool is one of
$\binom{245}{25} \approx 10^{34}$, so neither factor brings the search within
reach.

\textbf{Sets assembled to maximize coherence are not strategies.} Adding genes
one at a time so as to maximize coherence gives \textbf{56,619} distinct sets
over the 44 sizes the deletion gene sets occupy. Every one reaches a
percentile of $1.000$, so the assembly works, and ranked against the deletion
gene sets they come first almost every time (area \aucGreedy{}). None of them
coincides with any of the 18,566 distinct gene sets of the database, and the
largest Jaccard coefficient between an assembled set and any of the 945 is
$0.40$. Sets assembled from the universe draw between 11\% and 20\% of their
genes from the pool, against the 18.3\% the pool occupies in the universe: the
genes that strategies use are reached at the rate of chance.

\textbf{The hardest comparison fails.} Removing a gene from a minimal
strategy leaves a set that does not couple growth to its target but still shares
all but one of its genes with one that does. Against such sets the area is
\aucSubset{}, and it stays between \aucSubsetLo{} and \aucSubsetHi{} in every
size band. The change in percentile points the way a working filter would: of the
\subsetN{} single-gene subsets, \subsetUp{} have a \emph{higher} percentile
than the strategy they came from, and the median change is \subsetMed{} (sign
test $p < 2\times10^{-16}$). The direction is an artifact of the scale.
Percentiles are bounded at 1 and the deletion gene sets sit at a median of
\cohStrat{}, so a symmetric change in coherence falls more often than it
rises. Random sets matched to each strategy in size and in percentile behave
identically: \subsetUpCtl{} of their one-gene subsets rise, with a median
change of \subsetMedCtl{}, and the two distributions of changes do not differ
(Wilcoxon $p = \subsetWilcox{}$). Nothing in the
comparison responds to the loss of growth coupling.

Coherence is therefore usable as a coarse filter and not as a criterion. It
ranks a deletion gene set above a random set of the same size in about
\aucMid{} of pairs once the sets are large enough for the percentile to
resolve, which is a real gain over chance; but it does not distinguish a
strategy from a set that differs by one gene, and the sets that maximize it are
not strategies at all. The weak demand of Section~\ref{sec:stage1} is met in
the direction tested and in that direction only.

\section{Discussion}

\subsection{What Has and Has Not Been Validated}

The production predictions of MetNetComp have not been validated here, and the
data available cannot validate them. A prediction concerns a strain carrying
several deletions at once, and the single-gene-deletion metabolome supplies the
additive part of the response. Asking the additive part to reproduce the
prediction fails, as Section~\ref{sec:stage1} shows, and the failure is a
property of what was demanded rather than evidence against the database.

What has been established is weaker. The genes that MetNetComp assembles into
one strategy respond, as single gene deletions, in a mutually consistent
direction: the median percentile of the coherence of the 945 deletion gene
sets is $\cohStrat$,
against $0.500$ for random sets of the same size and $\ctlPool$ for random
sets drawn from the 245 strains that strategies use. Membership of the pool,
adjacency in the metabolic network and the magnitude of the individual effects
do not account for it; gene sets that share an annotated subsystem reproduce a
larger part, which places the coherence of gene-deletion strategies alongside
pathway organization rather than explaining it away
(Section~\ref{sec:controls}), and truncation to components 2 and 3 raises
strategies while leaving those pathways where they were
(Section~\ref{sec:truncation-results}). A design whose parts pulled against
one another would have the additive part working against the intended
outcome; the designs examined here do not. Consistency of the additive part is
a necessary condition rather than a sufficient one, and the result should be
read in that register.

The decomposition adds nothing that the single-gene-deletion data does not
hold: decomposition and truncation are linear operations, so what they return
is another function of the additive part. What truncation changes, and what
follows for the published $z$-scores, is set out in Supplementary Section S14.

One further result concerns the database rather than the strategies: the
targets of the deletion gene sets are not a random draw from the measured
metabolites with respect to their direction in the plane of components 2 and 3
(Supplementary Section S5). Which strategy aims at which target, however, is
not recoverable, consistent with the limits of the additive part.

\subsection{Consequences for Users of the Database}

Three observations bear on how the database is used.

First, alternative genes are complex subunits rather than isozymes, a point
that follows from negating the GPR rules and that was confirmed against the
rules of iML1515 (Section~\ref{sec:redundancy}). Expanding over alternative genes multiplies the 26,792
strategies into 295,438 variants. A user who implements a strategy is choosing
among those variants, usually without noticing.

Second, the choice is not free. Subunits of one complex are interchangeable in
iML1515 and not in the measured metabolome: \gene{nuoA} departs from the
other twelve subunits of NADH dehydrogenase~I by more than any other
substitution examined (Section~\ref{sec:swap}). A strategy implemented through one subunit and a
strategy implemented through another are the same strategy to flux balance
analysis and different experiments in practice.

Third, counting genes and counting blocked reactions are different operations.
Isozymes enter a strategy together because all members must be deleted, so the
thirteen genes that occur in more than half of the 945 deletion gene sets
correspond to seven reactions (Supplementary Section S4).
Statements of the form ``this many genes must be deleted'' and ``this many
routes must be blocked'' should be kept apart.

\subsection{Limitations}
\label{sec:discussion-limits}

\begin{itemize}
\item \textbf{No multiple-gene-deletion measurements.} The production
      predictions concern strains carrying several deletions at once, and no
      such measurements exist at the scale of the database, so only the
      additive part of the response could be tested.
\item \textbf{Isomers are not resolved.} Flow-injection mass spectrometry does
      not separate compounds of equal $m/z$. Merging compounds with the same
      ions reduces 2,472 compounds to 1,402 distinct ion patterns, which leaves
      \nTargets{} independent observations
      (Section~\ref{sec:strongtest}). Counting one compound as several ions
      also raises the coherence (Supplementary Section S7), so the redundancy
      contributes to the result without accounting for it.
\item \textbf{Collapsing isozymes lowers the measured coherence.} The present
      work does not adopt the collapse as a correction, for the reasons given
      in Section~\ref{sec:redundancy-results}; collapsing leaves the deletion
      gene sets at $\collStrat$ against $\ctlPool$ for random sets drawn from
      the pool.
\item \textbf{The area under the curve depends on what counts as a negative.}
      Four kinds of set are used, and the area runs from \aucMid{} against
      random sets of the same size down to \aucGreedy{} against sets assembled to maximize coherence (Section~\ref{sec:search}). No single number says how well
      coherence identifies a deletion gene set; the four together say where it
      works and where it does not.
\end{itemize}

\subsection{Outlook}

One use of the result is available and another is ruled out. Coherence ranks a
deletion gene set above a random gene set of the same size often enough to act
as a coarse filter before the growth-coupling test
(Section~\ref{sec:search}). What it cannot do is serve as the criterion the
search tests against: sets assembled to maximize coherence never coincide with
a strategy, and removing a gene from a minimal strategy, which destroys growth
coupling by construction, changes the percentile no more than removing a gene
from a random set of the same percentile. Coherence narrows the field that
growth coupling selects from; it does not make the selection.

The experiment that would settle the production predictions is the one that
does not exist: multiple-gene-deletion strains measured at the scale of the
database. The smallest useful step is narrower. Thirteen genes occur in more than half of
the 945 deletion gene sets and collapse to seven groups, each being
the genes that must all be deleted to stop one reaction (Supplementary
Section S4). The
most frequent of the seven, \gene{focA}, already appears in deletion gene sets
kept for 132 targets, so a strain carrying deletions of all seven, together
with the small number of target-specific genes for a few representative
targets, would test the central claim of growth coupling on a handful of
constructions rather than on tens of thousands. The present analysis identifies
which constructions are worth the effort, and the alternative-gene expansion
identifies which variant of each construction is the one actually being tested.


\section*{Data and Code Availability}
All data are public: the metabolome data from EBI BioStudies S-BSST5
\cite{fuhrer2017}, the gene-deletion strategies from MetNetComp
\cite{tamura2023}, iML1515 from BiGG \cite{king2016} and the gene annotation
table from PRECISE-1K \cite{lamoureux2023}. Code that reproduces every number
and figure, together with the execution logs, the package versions and the
session information, is at
\url{https://github.com/tagtag/TDbasedUFE_MetNetComp}. The analysis is written
in the R language.

\section*{Acknowledgments}
The authors used Claude (Anthropic) in preparing this work. The AI system was
used to draft and revise the text of the manuscript and the supplementary
material, and to write the R scripts that carry out the analyses and produce
the figures. The authors designed the study, inspected and verified all code
and results, and take full responsibility for the content of this paper.



\end{document}